\documentclass[conference]{IEEEtran}
\IEEEoverridecommandlockouts

\usepackage{cite}
\usepackage{amsmath,amssymb,amsfonts}
\usepackage{algorithmic}
\usepackage{graphicx}
\usepackage{textcomp}
\usepackage{xcolor}
\usepackage{makecell}
\def\BibTeX{{\rm B\kern-.05em{\sc i\kern-.025em b}\kern-.08em
		T\kern-.1667em\lower.7ex\hbox{E}\kern-.125emX}}
\begin{document}
	
		\title{Empirical Analysis and Modeling of UAV Micro-Doppler Features for 6G ISAC Channels \\
	}
		
	\author{
		\IEEEauthorblockN{
			Yuanpeng Pei$^{*}$,
			Yuxiang Zhang$^{\dagger}$,
			Jianhua Zhang$^{\dagger}$,
			Yameng Liu$^{\ddagger}$,
			Shilin Luo$^{\dagger}$,
			and Guangyi Liu$^{*}$
		}
		
		\IEEEauthorblockA{
			$^{*}$ZGC Institute of Ubiquitous-X Innovation and Applications,
			Beijing 100080, China\\
			$^{\dagger}$State Key Laboratory of Networking and Switching Technology,\\
			Beijing University of Posts and Telecommunications, Beijing 100876, China\\
			$^{\ddagger}$State Key Laboratory of Space Network and Communications, Tsinghua University, Beijing 100084, China
		}
	}
	
	\maketitle
	
	\begin{abstract}
		Low-altitude sensing is a key application of 6G Integrated Sensing and Communication (ISAC), where micro-Doppler features help distinguish UAVs from other objects. Modeling UAV micro-Doppler in ISAC channels is therefore important for accurately describing target responses. However, most existing models assume idealized rotor motion and may not fully capture the micro-Doppler features observed in practical measurements. To address this issue, a monostatic channel measurement campaign is conducted for a UAV at 15~GHz. The measurements show periodic micro-Doppler features caused by the rotating blades, while the negative-frequency components are often weaker or occasionally absent. Based on these observations, a modified-sinusoidal model is proposed. A peak-shape factor describes the periodic blade peaks, while a direction-dependent scaling factor accounts for the weak or missing negative-frequency components. The proposed model is evaluated against the measurements and shows good agreement in terms of peak timing, peak amplitude, and overall Doppler variation. The model provides a compact measurement-based description of UAV micro-Doppler in low-altitude ISAC channels.
	\end{abstract}
	
	
	\section{Introduction}
	
	Low-altitude sensing is a key application of sixth-generation (6G) Integrated Sensing and Communication (ISAC) \mbox{\cite{zhang2026channelmodeling,gong2025channelmodeling,wang2025digitaltwin}}, where reliable detection and recognition of aerial targets such as unmanned aerial vehicles (UAVs) are essential \mbox{\cite{gonzalez2024isacrevolution,zhang2024isacchannel,zhang2024channelprospects,zhang2024isacstandardization,zhang2025isacvalidation}}. In addition to the main Doppler shift caused by target translation, the periodic motion of rotor blades introduces time-varying frequency modulations, commonly referred to as micro-Doppler signatures \cite{chen2006microdoppler}. These signatures reveal fine motions such as rotor rotation and wing flapping and therefore provide useful information for distinguishing UAVs from birds and other low-altitude objects \cite{rahman2018dronebird,wei2025uavrotor}. Realistic characterization and modeling of UAV micro-Doppler features are thus important for describing time-varying target responses and evaluating sensing performance in ISAC channels \cite{zhang2026rcsmodel,liu2024sharedcluster}.
	
	Existing measurement studies have investigated UAV micro-Doppler signatures across different frequency bands and sensing platforms. K- and W-band measurements have compared UAV rotor signatures with bird wing-flapping signatures, FMCW radar measurements have been used to analyze rotor-related features, and ISAC testbeds have enabled micro-Doppler extraction and target recognition \cite{rahman2018dronebird,reddy2021uavmicrodoppler,wei2025uavrotor}. Although these studies demonstrate the value of micro-Doppler signatures for UAV sensing, they mainly focus on feature analysis, detection, and classification, while relatively few convert measured characteristics into compact parametric representations for target-response generation and ISAC channel evaluation.
	
	From the modeling perspective, classical micro-Doppler theory describes the Doppler modulation caused by periodic target motion \cite{chen2006microdoppler}. Subsequent UAV models have considered rotor geometry, radar configurations, measured motor speeds, and distributed ISAC sensing \cite{passafiume2021uavmodel,white2022motorspeed,costa2024distributedisac}. However, these models often rely on ideal periodic motion and simplified scattering. Measurement and simulation studies show that changes in blade orientation can produce brief strong echoes, while the detailed signatures may also vary with radar frequency and propeller geometry \cite{rahman2018dronebird,moore2024dronesimulation,gong2020rotatingblades}. Therefore, a simple sinusoidal trajectory may not fully describe measured UAV micro-Doppler responses, motivating further measurement-based modeling.
	
	To address this gap, this paper investigates UAV micro-Doppler characteristics through channel measurements and develops a compact measurement-based model. The main contributions are summarized as follows:
	
	\begin{itemize}
		\item A 15~GHz monostatic UAV channel measurement is conducted. The measurements reveal recurring blade-induced peaks and asymmetric positive- and negative-frequency responses, with weaker or occasionally absent negative-frequency components.
		
		\item Based on these measured characteristics, a compact modified-sinusoidal model is developed. A peak-shape factor describes the periodic blade peaks, while direction-dependent scaling factors account for the weak or missing negative-frequency components.
		
		\item The proposed model is evaluated against the measurements at both the peak and boundary levels. The results show good agreement in terms of peak timing, peak amplitude, and overall Doppler variation.
	\end{itemize}
	
	The remainder of this paper is organized as follows. Section~II introduces the measurement platform and data processing procedure. Section~III analyzes the measured micro-Doppler characteristics. Section IV presents the proposed model and its evaluation, and Section V concludes the paper.
	
	\section{Measurement Platform and Data Processing}
	
	\subsection{Measurement Platform}
	
\begin{figure}[!h]
		\centering
		\includegraphics[width=1.0\linewidth]{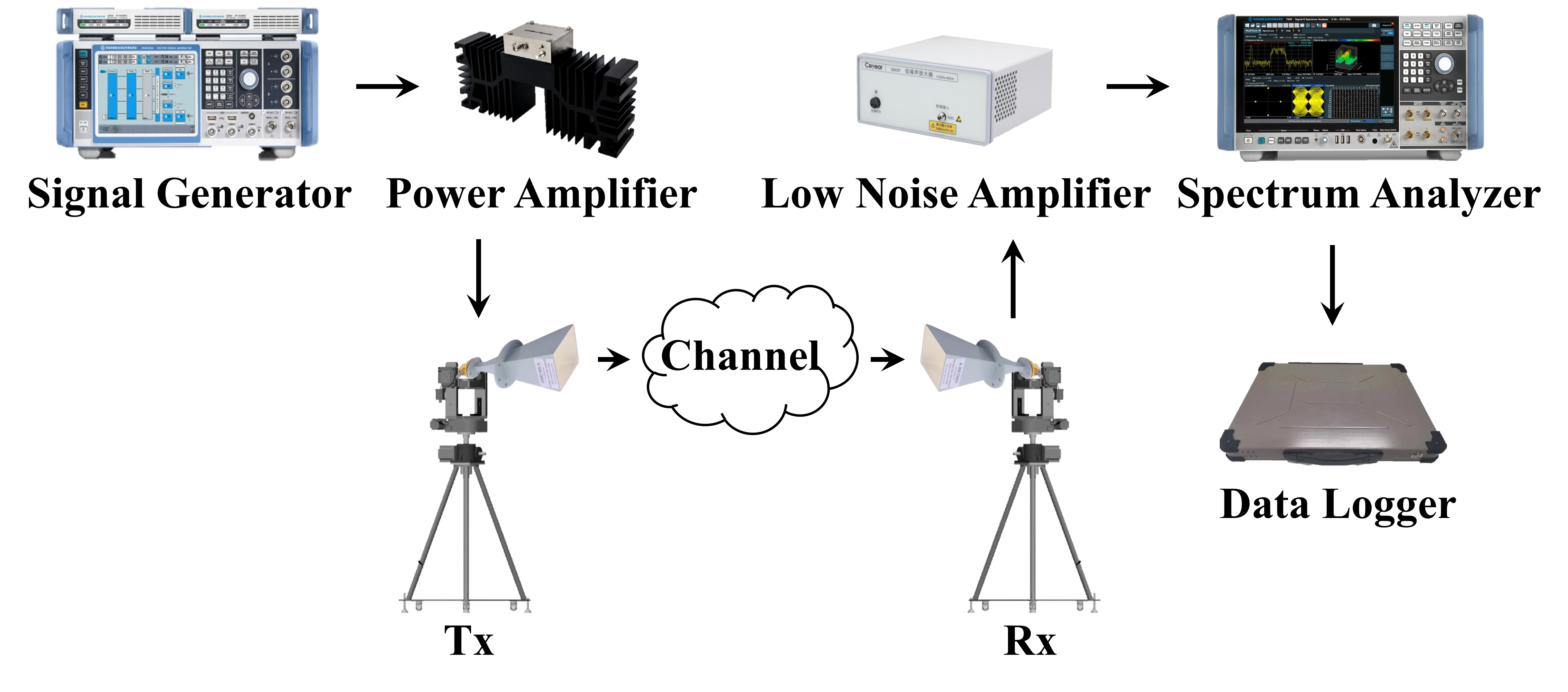}
		\caption{Schematic of the UAV channel measurement platform.}
		\label{fig:platform}
	\end{figure}

	A wideband channel measurement platform was employed to acquire the time-varying response of the UAV, as illustrated in Fig.~\ref{fig:platform}. The sounding signal generated by the signal generator was amplified by the power amplifier and radiated toward the UAV through the Tx antenna. The target-scattered signal was received by the Rx antenna, amplified by the low-noise amplifier, analyzed by the spectrum analyzer, and recorded by the data logger for subsequent channel processing.
	
\begin{figure}[!h]
		\centering
		\begin{minipage}[t]{0.48\linewidth}
			\centering
			\includegraphics[width=\linewidth]{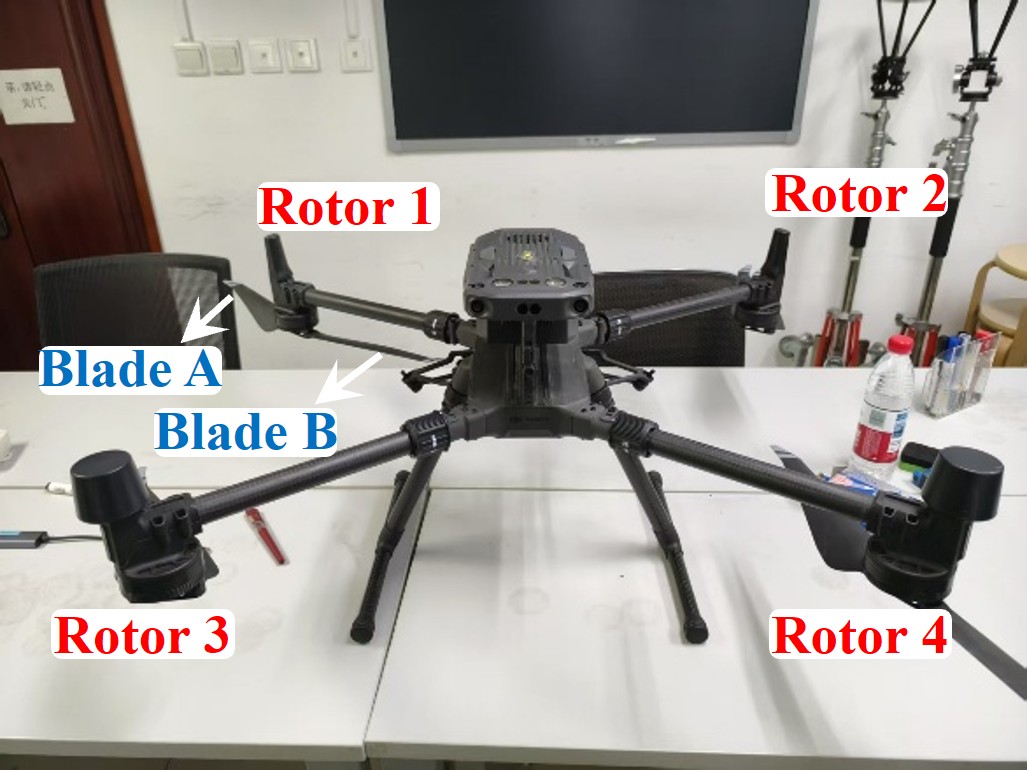}\\
			\footnotesize (a)
		\end{minipage}
		\hfill
		\begin{minipage}[t]{0.48\linewidth}
			\centering
			\includegraphics[width=\linewidth]{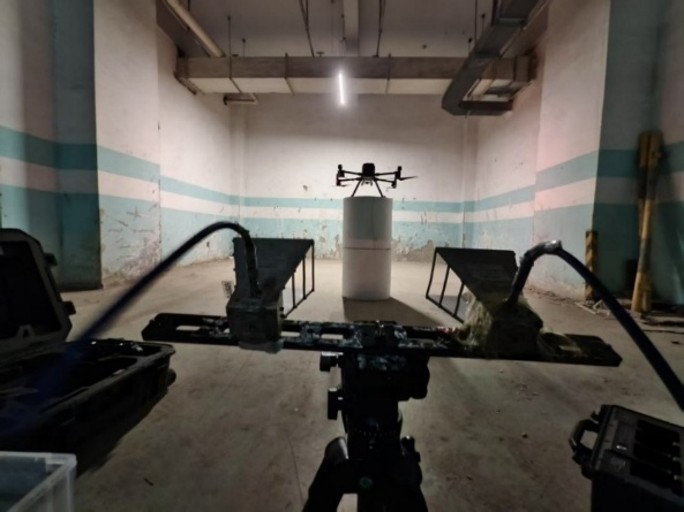}\\
			\footnotesize (b)
		\end{minipage}
		\caption{Photographs of the measured UAV and measurement environment: (a) DJI Matrice 350 RTK UAV and (b) indoor basement measurement site.}
		\label{fig:measurement_environment}
	\end{figure}

	The measured target was a DJI Matrice 350 RTK UAV equipped with four rotors, each consisting of two blades, as shown in Fig.~\ref{fig:measurement_environment}(a). The measurement was conducted in an indoor basement without other moving objects, as shown in Fig.~\ref{fig:measurement_environment}(b). The UAV was placed on a foam support to suppress translational motion while its rotors remained operating, allowing the blade-induced time-varying Doppler components to be observed under a stationary target position. The Tx and Rx antennas were co-located to form a monostatic sensing configuration. Both antennas were directed toward the UAV with an elevation angle of approximately $30^{\circ}$. The carrier frequency and measurement bandwidth were 15~GHz and 600~MHz, respectively.
	
	\subsection{Data Processing}
	
	The measured data are first processed to obtain a sequence of channel impulse responses (CIRs), denoted by $h(t,\tau)$, where $t$ represents slow time and $\tau$ denotes propagation delay. To identify the propagation components associated with the UAV, the normalized power-delay-time profile is calculated as:
	
	\begin{equation}
		P_{\mathrm{dB}}(t,\tau)
		=
		10\log_{10}
		\frac{|h(t,\tau)|^2}
		{\displaystyle\max_{t,\tau}|h(t,\tau)|^2}.
		\label{eq:pdt}
	\end{equation}
	
	Based on the power-delay-time profile, a set of delay bins containing the dominant UAV-related components is selected for subsequent processing, while the delay bins outside this range are excluded. The set of retained delay bins is denoted by $\mathcal{T}_{\mathrm{UAV}}$. For each retained delay bin, the best-fit linear trend, including its constant offset, is removed along the slow-time dimension to suppress residual static components and slow linear drifts, yielding the detrended CIR $\widetilde{h}(t,\tau)$.
	
	A sliding-window fast Fourier transform (FFT) is then applied to $\widetilde{h}(t,\tau)$ along the slow-time dimension to obtain the time-varying Doppler spectrum of each retained delay bin. Since the UAV-related response may be distributed over several neighboring delay bins, the resulting spectral powers are summed at each corresponding time--frequency point across the selected delay bins to obtain the overall micro-Doppler spectrogram:
	
	\begin{equation}
		S(t,f)
		=
		\sum_{\tau\in\mathcal{T}_{\mathrm{UAV}}}
		\left|
		\operatorname{FFT}_{t}
		\left\{
		\widetilde{h}(t,\tau)
		\right\}
		\right|^2,
		\label{eq:spectrogram}
	\end{equation}
	where $f$ denotes the Doppler frequency. This power-domain accumulation combines the micro-Doppler energy distributed across different UAV-related delay bins and improves the visibility of the blade-induced Doppler signatures. For visualization and subsequent feature extraction, the spectrogram is normalized as:
	
	\begin{equation}
		S_{\mathrm{dB}}(t,f)
		=
		10\log_{10}
		\frac{S(t,f)}
		{\displaystyle\max_{t,f}S(t,f)}.
		\label{eq:normalized_spectrogram}
	\end{equation}
	
	Based on the normalized spectrogram, the upper and lower Doppler envelopes are extracted over slow time. At each slow-time instant, the outermost positive and negative Doppler frequencies associated with the UAV-related spectral energy are defined as the positive- and negative-frequency Doppler boundaries, respectively. The normalized spectrogram and the extracted Doppler boundaries are analyzed in the following section to characterize the measured UAV micro-Doppler features.
	
	\section{Measurement Results and Feature Analysis}
	
	\subsection{Measurement Results}
	
\begin{figure}[!h]
		\centering
		\includegraphics[width=0.95\linewidth]{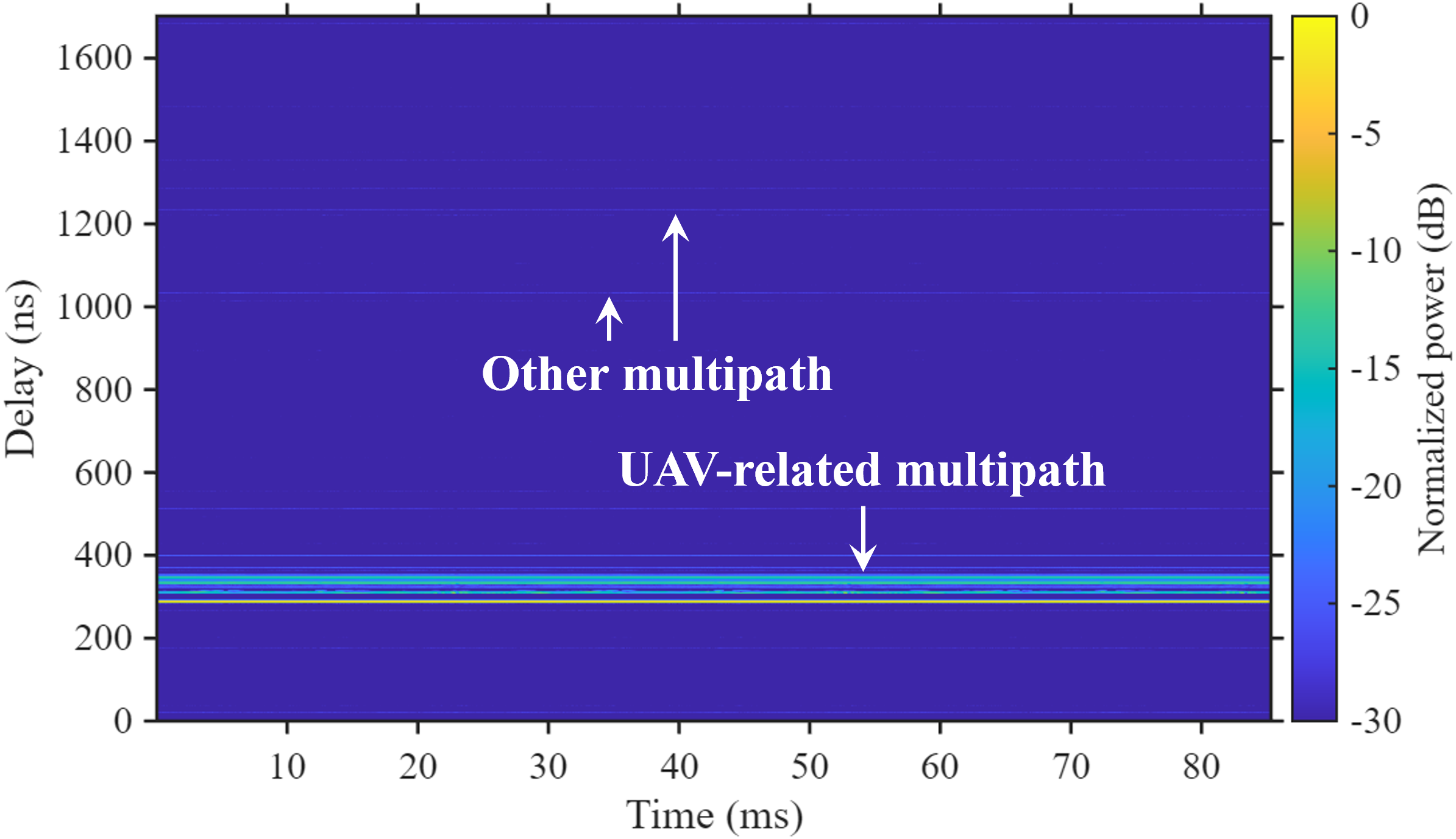}
		\caption{Measured UAV-related power-delay-time profile.}
		\label{fig:pdt}
	\end{figure}

	Fig.~\ref{fig:pdt} shows the normalized power-delay-time profile obtained from the measured CIR sequence. Several persistent propagation components can be observed at different delays. Based on their delay locations and temporal continuity, the components around 300--350~ns are identified as UAV-related responses and retained for subsequent micro-Doppler extraction. The weaker components at larger delays are mainly associated with environmental reflections outside the selected UAV-related delay region.
	
\begin{figure}[!h]
		\centering
		\includegraphics[width=0.95\linewidth]{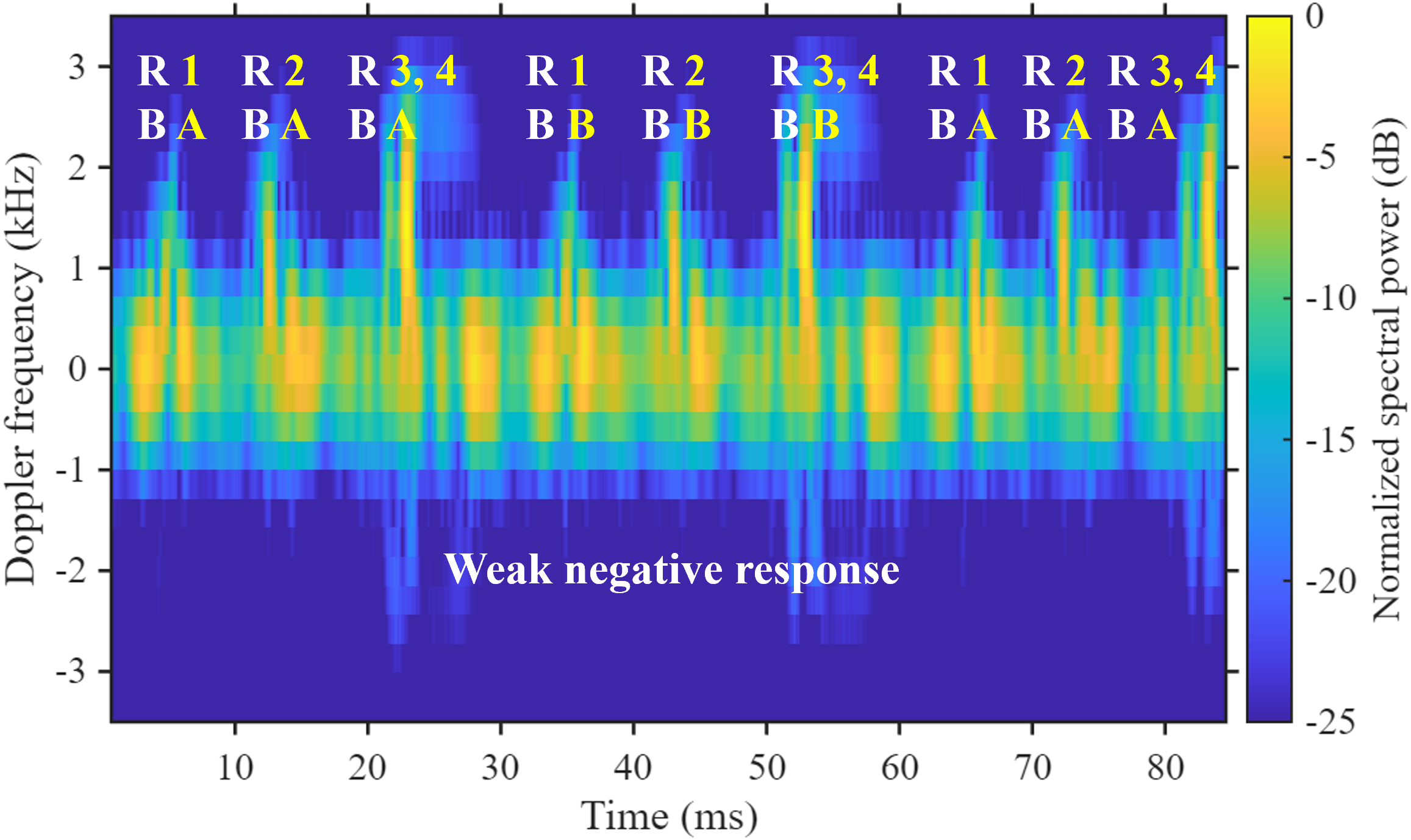}
		\caption{Measured UAV micro-Doppler spectrogram with inferred rotor-blade peak assignments.}
		\label{fig:spectrogram}
	\end{figure}

	Fig.~\ref{fig:spectrogram} presents the normalized UAV micro-Doppler spectrogram obtained by accumulating the Doppler powers of the selected delay components. The horizontal and vertical axes represent slow time and Doppler frequency, respectively, while the color indicates normalized spectral power. Several narrow peaks appear repeatedly in the positive- and negative-frequency regions, revealing the periodic Doppler modulation produced by the rotating blades. In the annotations, R and B denote rotor and blade, respectively. These rotor-blade labels represent inferred associations based on the relative peak locations and periodic patterns rather than directly synchronized rotor-wise measurements.

	The peaks assigned to Rotors~3 and~4 occur at similar slow-time instants and therefore partially overlap in the spectrogram. In addition, a relatively broad spectral component is observed around zero Doppler. This component may be caused by residual near-static responses, spectral spreading introduced by the finite sliding FFT window, and blade returns with small instantaneous radial velocities.
	
\begin{figure}[!h]
		\centering
		\includegraphics[width=0.95\linewidth]
		{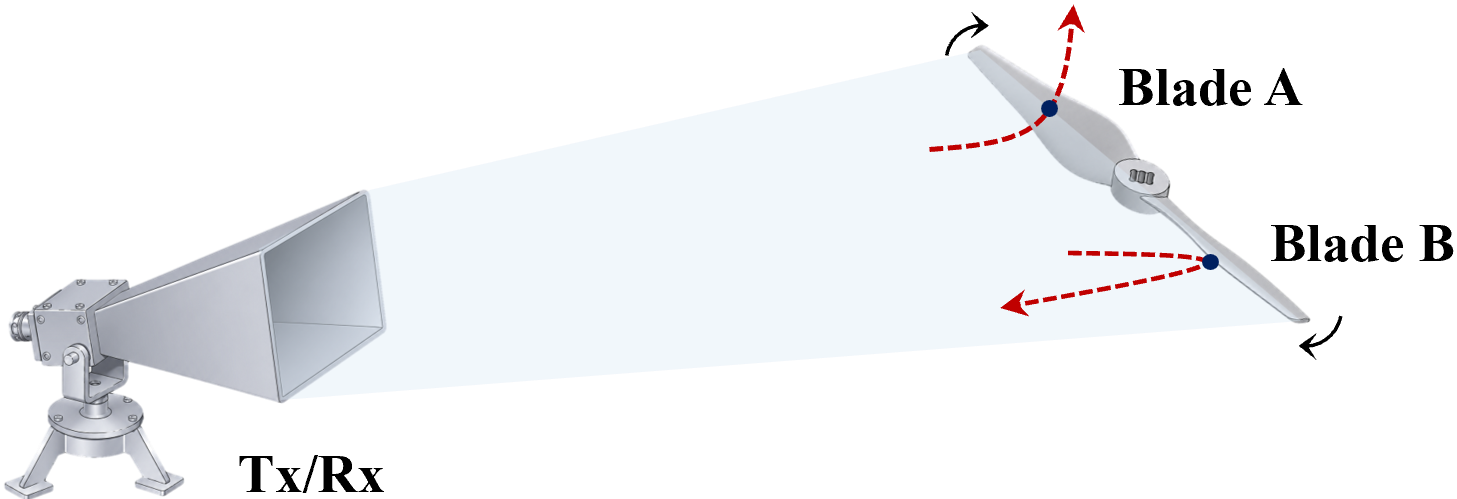}
		\caption{Orientation-dependent blade scattering toward the radar.}
		\label{fig:blade_scattering}
	\end{figure}

	Another notable characteristic is the asymmetry between the positive- and negative-frequency components. As illustrated in Fig.~\ref{fig:blade_scattering}, the blades alternately move toward and away from the radar during each rotation cycle, while their backscattered powers vary with blade orientation. Consequently, the approaching and receding blade motions may produce markedly different echo powers even at similar Doppler magnitudes. This orientation-dependent scattering may explain the weaker or occasionally absent negative-frequency components observed in Fig.~\ref{fig:spectrogram}.
	
	These periodic and direction-dependent characteristics are further quantified through Doppler-boundary analysis in the following subsection.
	
	\subsection{Micro-Doppler Feature Analysis}
	
	The positive- and negative-frequency Doppler boundaries extracted from the measured spectrogram are denoted by $f_{+}(t)$ and $f_{-}(t)$, respectively.	To visualize these recurring patterns, the positive- and negative-frequency boundaries are separately reconstructed using periodic Gaussian-pulse functions with a common repetition interval. The value of this interval is quantified below through autocorrelation analysis. 
	
\begin{figure}[!h]
		\centering
		\includegraphics[width=0.90\linewidth]{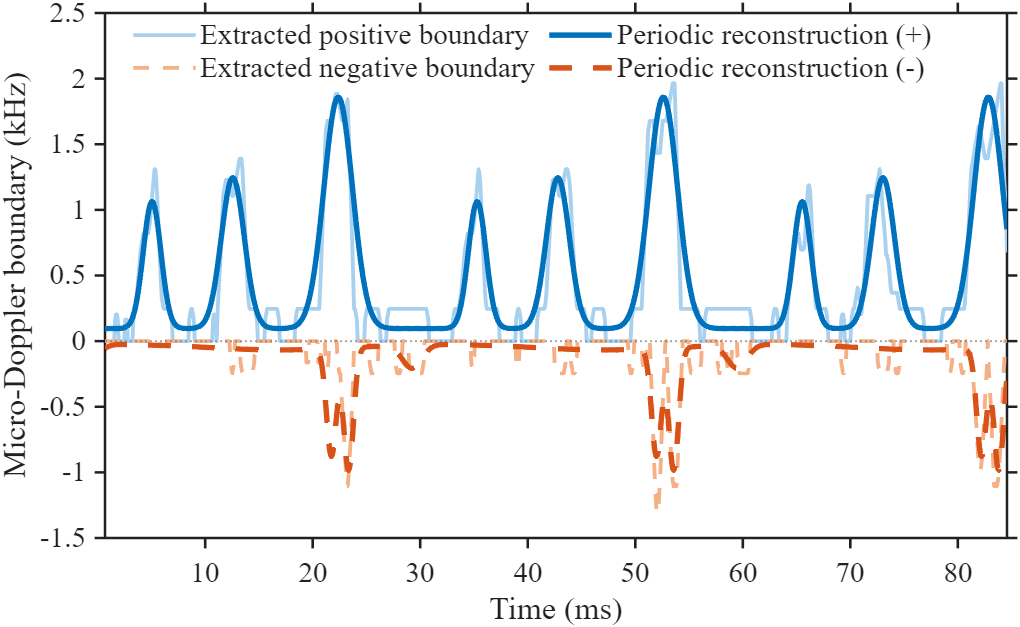}
		\caption{Periodic reconstruction of the extracted micro-Doppler boundaries.}
		\label{fig:reconstruction}
	\end{figure}

	As shown in Fig.~\ref{fig:reconstruction}, the reconstructed positive-frequency boundary follows the main recurring peaks and exhibits a relatively stable periodic pattern. In comparison, the negative-frequency boundary is weaker, less regular, and occasionally absent. This difference indicates that the blade responses vary not only periodically but also with the radial-motion direction.
	
	The common repetition interval is then quantitatively estimated from both Doppler boundaries. Their magnitudes are combined into a boundary-activity sequence:
	
	\begin{equation}
		a(t)
		=
		\left|f_{+}(t)\right|
		+
		\left|f_{-}(t)\right|,
		\label{eq:boundary_activity}
	\end{equation}
	where $a(t)$ combines the periodic information from both frequency sides and does not represent a physical Doppler frequency. After temporal smoothing, the normalized autocorrelation of $a(t)$ is calculated to identify the dominant repetition interval.
	
\begin{figure}[!h]
		\centering
		\includegraphics[width=0.90\linewidth]{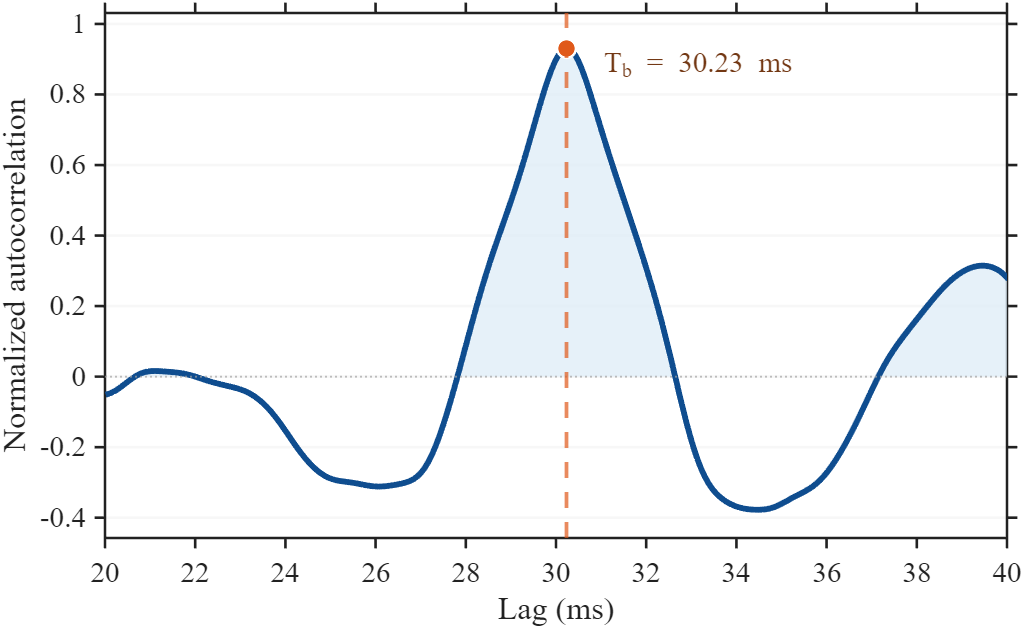}
		\caption{Normalized autocorrelation for UAV micro-Doppler period estimation.}
		\label{fig:period}
	\end{figure}

	As shown in Fig.~\ref{fig:period}, the first prominent nonzero-lag autocorrelation peak occurs at $T_{\mathrm{b}}=30.23$~ms, corresponding to the repetition interval between successive blade-induced peaks. Since each rotor contains two blades, two blade peaks occur during one complete rotor revolution. The rotor period is therefore estimated as:
	
	\begin{equation}
		T
		=
		2T_{\mathrm{b}}
		=
		60.46~\mathrm{ms}.
		\label{eq:rotor_period}
	\end{equation}
	
	These results motivate the peak-shape factor and direction-dependent scaling factor introduced in the following section.
	
	\section{Micro-Doppler Modeling and Evaluation}
	
	\subsection{Model Formulation}
	
	For a blade scatterer undergoing uniform circular motion, its radial velocity and micro-Doppler frequency vary sinusoidally with time \cite{chen2006microdoppler,chen2019microdopplerbook}, giving the conventional blade-level trajectory $A_m\sin\theta_{m,n}(t)$. To describe the narrow peaks and direction-dependent variations observed in Section~III, a modified-sinusoidal model is developed for a UAV with $M$ rotors and $N$ equally spaced blades per rotor.
	
	All rotors are assumed to share a common rotation period $T$ and peak-shape factor $p$, while the Doppler amplitude, initial phase, and direction-dependent scaling factor may vary among different rotors. The blade-level micro-Doppler components are represented by:
	
	\begin{equation}
		\mathcal{F}_{\mathrm{d}}(t)
		=
		\left\{
		f_{m,n}(t)
		\right\}_{\substack{m=1,\ldots,M\\n=1,\ldots,N}},  
		\label{eq:md_set}
	\end{equation}
	where the component generated by the $n$-th blade of the $m$-th rotor is modeled as:
	
	\begin{equation}
		f_{m,n}(t)
		=
		A_m
		\sin\theta_{m,n}(t)
		\left|
		\sin\theta_{m,n}(t)
		\right|^{p-1}
		c_m\!\left(\theta_{m,n}(t)\right).
		\label{eq:md_model}
	\end{equation}
	
	The blade phase is defined as:
	
	\begin{equation}
		\theta_{m,n}(t)
		=
		\frac{2\pi t}{T}
		+
		\phi_m
		+
		\frac{2\pi(n-1)}{N},
		\label{eq:blade_phase}
	\end{equation}
	where $A_m$, $\phi_m$, and $T$ denote the Doppler amplitude, initial phase, and rotor period, respectively. The term $2\pi(n-1)/N$ represents the equal angular spacing between the blades of each rotor.
	
	To account for the orientation-dependent variation in the blade response, the scaling factor $c_m(\theta)$ is defined as:
	
	\begin{equation}
		c_m(\theta)
		=
		\begin{cases}
			1, & \sin\theta \geq 0,\\
			\alpha_m, & \sin\theta < 0,
		\end{cases}
		\qquad
		0\leq\alpha_m\leq1.
		\label{eq:correction_factor}
	\end{equation}
	
	The peak-shape factor $p\geq1$ controls the temporal concentration of the periodic Doppler peaks. When $p=1$, the model reduces to the conventional sinusoidal trajectory, whereas increasing $p$ produces narrower peaks around its extrema. The factor $\alpha_m$ adjusts the relative response strength associated with opposite radial-motion directions. When $\alpha_m=1$, the conventional symmetric scaling is retained, whereas a smaller $\alpha_m$ introduces a stronger direction-dependent imbalance. Both factors are incorporated into the same blade-level function, so $f_{m,n}(t)$ represents a complete and continuous micro-Doppler trajectory.
	
	The positive and negative outer envelopes of all blade-level components form the model-generated Doppler boundaries, which describe the time-varying Doppler extent of the UAV response.
	
	\subsection{Parameter Determination}
	
	The parameters of the proposed model include $M$, $N$, $T$, $A_m$, $\phi_m$, $p$, and $\alpha_m$. The values of $M$ and $N$ are specified by the UAV configuration, while $T$ is obtained from the blade-peak repetition interval estimated in Section~III-B. Since the positive-frequency boundary contains clearer and more repeatable peaks than the negative-frequency boundary, it is used to determine $A_m$, $\phi_m$, and $p$. The negative-frequency response is described by the direction-dependent scaling factors $\alpha_m$.
	
	The measured UAV has $M=4$ rotors and $N=2$ blades per rotor. Based on the blade-peak repetition interval obtained in Section~III-B, the rotor period is set to $T=2T_{\mathrm{b}}=60.46$~ms.
	
	To determine the Doppler amplitudes $A_m$ and initial phases $\phi_m$, the positive-frequency boundary is folded with period $T_{\mathrm{b}}$ to combine repeated periods into a representative profile. The resolved peak amplitudes are used to determine $A_m$, while their time locations are used to align the modeled components with the measured peaks. Taking the first blade of each rotor as the reference, its modeled component reaches the positive maximum when $\theta_{m,1}(t)=\pi/2$. Therefore, the initial phase is given by:
	
	\begin{equation}
		\phi_m
		=
		\frac{\pi}{2}
		-
		\frac{2\pi t_m^{\mathrm{pk}}}{T},
		\label{eq:phase_estimation}
	\end{equation}
	where $t_m^{\mathrm{pk}}$ denotes the corresponding measured peak time from the beginning of the analyzed interval. The phases of the remaining blades are determined by the angular offset $2\pi(n-1)/N$ in (\ref{eq:blade_phase}) and do not need to be estimated separately. In the present measurement, only three distinct peaks can be resolved from the folded positive-frequency boundary, although the measured UAV has four rotors. The merged response is therefore represented by two effective components with close phases and similar amplitudes.
	
	The peak-shape factor $p$ is estimated from the widths of representative positive-frequency peaks. After normalizing each selected peak to unit height, let $\Delta t_{j,r}$ denote the time interval from the center of the $j$th peak to the point where its normalized amplitude decreases to a relative level $r$. According to the proposed model and $T=2T_{\mathrm{b}}$, the peak width satisfies:
	
	\begin{equation}
		r
		=
		\left[
		\cos\left(
		\frac{\pi\Delta t_{j,r}}{T_{\mathrm{b}}}
		\right)
		\right]^p.
		\label{eq:peak_level_relation}
	\end{equation}
	
	The corresponding estimate of $p$ is:
	
	\begin{equation}
		p_{j,r}
		=
		\frac{\ln r}
		{\ln\left[
			\cos\left(
			\pi\Delta t_{j,r}/T_{\mathrm{b}}
			\right)
			\right]}.
		\label{eq:p_estimation}
	\end{equation}
	
	The estimates obtained from several relative amplitude levels and valid peaks are combined using their median to obtain the peak-shape factor.
	
	The direction-dependent scaling factors $\alpha_m$ are selected according to the visibility and relative strength of the measured responses in the negative-frequency region. A value of $\alpha_m=0$ represents an absent or unstable response, while $0<\alpha_m<1$ represents a visible but attenuated response. The resulting model parameters are summarized in Table~\ref{tab:model_parameters}.
	
	\begin{table}[!h]
		\caption{Parameters used in the proposed model.}
		\label{tab:model_parameters}
		\centering
		\small
		\renewcommand{\arraystretch}{1.10}
		\setlength{\tabcolsep}{5pt}
		\begin{tabular}{lc}
			\hline
			Parameter & Value \\
			\hline
			Number of rotors $M$ & 4 \\
			Blades per rotor $N$ & 2 \\
			Rotor period $T$ & 60.46~ms \\
			Peak-shape factor $p$ & 55 \\
			Doppler amplitudes $\{A_m\}_{m=1}^{4}$ & $[1.19,1.30,1.86,1.83]$~kHz \\
			Initial phases $\{\phi_m\}_{m=1}^{4}$ & $[1.02,0.18,-0.85,-0.87]$~rad \\
			\makecell[l]{Direction-dependent scaling \\ factors $\{\alpha_m\}_{m=1}^{4}$}
			& \makecell[c]{$[0,0,0.60,0]$} \\
			\hline
		\end{tabular}
	\end{table}
	
	\begin{figure}[!h]
		\centering
		\includegraphics[width=0.90\linewidth]
		{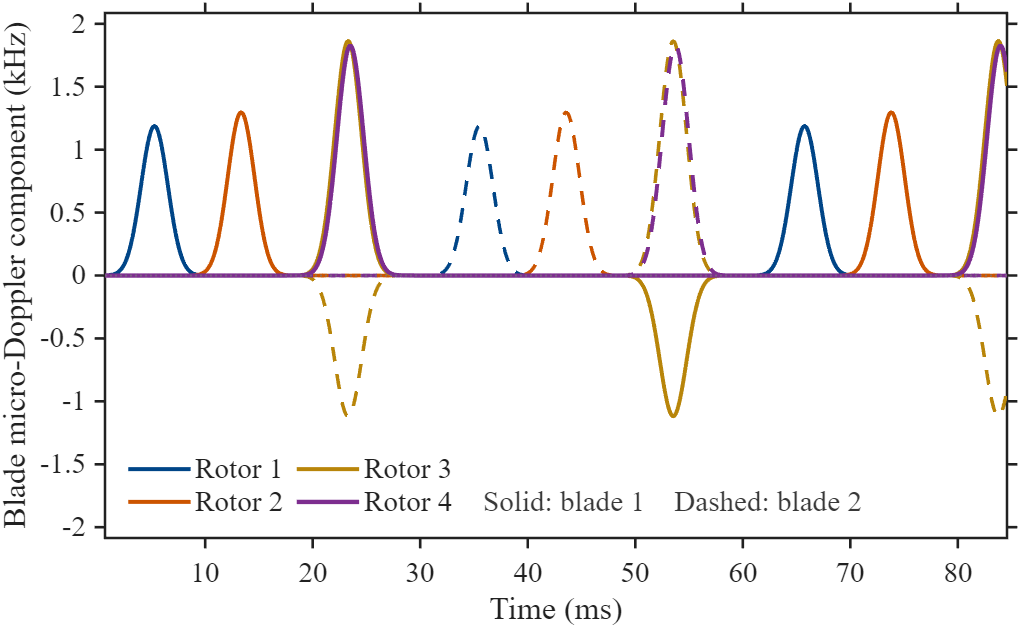}
		\caption{Generated blade-level micro-Doppler components. Solid and dashed curves denote the two blades of each rotor.}
		\label{fig:model}
	\end{figure}
	
	Fig.~\ref{fig:model} shows the eight blade-level micro-Doppler components generated using the parameters in Table~\ref{tab:model_parameters}. The solid and dashed curves represent the two blades of each rotor, with a phase difference of $\pi$. Components with close phases correspond to responses that cannot be clearly separated from the measured boundary. The positive and negative outer envelopes of all blade-level components form the model-generated Doppler boundaries.
	
	\subsection{Model Evaluation}
	
	The model is evaluated at both the peak level and the boundary level. At the peak level, the peak-time mean absolute error (MAE) and peak-amplitude mean absolute percentage error (MAPE) are used to evaluate the timing and amplitudes of the main peaks. At the boundary level, the root mean square error (RMSE) and Pearson correlation coefficient are used to evaluate the absolute error and temporal variation of the Doppler boundaries.
	
	For the peak-level evaluation, peaks are detected from the measured and model-generated positive-frequency boundaries. Each measured peak is paired with the nearest modeled peak when their time difference is within a fixed tolerance. For the resulting $K$ matched peak pairs, the peak-time MAE and peak-amplitude MAPE are defined as:
	
	\begin{equation}
		\begin{split}
			\mathrm{MAE}_{t}
			&=
			\frac{1}{K}
			\sum_{i=1}^{K}
			\left|
			t_i^{\mathrm{mod}}
			-
			t_i^{\mathrm{mea}}
			\right|,
			\\
			\mathrm{MAPE}_{A}
			&=
			\frac{100\%}{K}
			\sum_{i=1}^{K}
			\frac{
				\left|
				A_i^{\mathrm{mod}}
				-
				A_i^{\mathrm{mea}}
				\right|
			}{
				A_i^{\mathrm{mea}}
			}.
		\end{split}
		\label{eq:peak_metrics}
	\end{equation}
	Here, $t_i^{\mathrm{mea}}$ and $t_i^{\mathrm{mod}}$ denote the measured and modeled peak times, while $A_i^{\mathrm{mea}}$ and $A_i^{\mathrm{mod}}$ denote the corresponding peak amplitudes.
	
	For the boundary-level evaluation, the positive- and negative-frequency boundaries are considered separately. Let $s\in\{+,-\}$ denote the corresponding frequency side, and let $\mathcal{I}_s$ denote its set of valid time samples. The boundary RMSE is defined as:
	
	\begin{equation}
		\mathrm{RMSE}_{s}
		=
		\sqrt{
			\frac{1}{|\mathcal{I}_{s}|}
			\sum_{k\in\mathcal{I}_{s}}
			\left[
			f_{s}^{\mathrm{mod}}(t_k)
			-
			f_{s}^{\mathrm{mea}}(t_k)
			\right]^2
		}.
		\label{eq:branch_rmse}
	\end{equation}
	
	The Pearson correlation coefficient between the measured and modeled boundaries is calculated as:
	
	\begin{equation}
		\rho_s
		=
		\frac{
			\displaystyle
			\sum_{k\in\mathcal{I}_{s}}
			\left[
			f_s^{\mathrm{mea}}(t_k)-\overline{f}_s^{\mathrm{mea}}
			\right]
			\left[
			f_s^{\mathrm{mod}}(t_k)-\overline{f}_s^{\mathrm{mod}}
			\right]
		}{
			\displaystyle
			\sqrt{
				\sum_{k\in\mathcal{I}_{s}}
				\left[
				f_s^{\mathrm{mea}}(t_k)-\overline{f}_s^{\mathrm{mea}}
				\right]^2
			}
			\sqrt{
				\sum_{k\in\mathcal{I}_{s}}
				\left[
				f_s^{\mathrm{mod}}(t_k)-\overline{f}_s^{\mathrm{mod}}
				\right]^2
			}
		}.
		\label{eq:branch_correlation}
	\end{equation}
	Here, $\overline{f}_s^{\mathrm{mea}}$ and $\overline{f}_s^{\mathrm{mod}}$ denote the temporal means of the measured and modeled boundaries over $\mathcal{I}_s$, respectively. The RMSE measures the absolute difference between the two boundaries, whereas the correlation coefficient measures the similarity of their temporal variations.
	
	To provide an overall evaluation of both Doppler directions, the positive- and negative-frequency results are assigned equal weights. The joint-boundary RMSE and correlation coefficient are defined as:
	
	\begin{equation}
		\begin{split}
			\mathrm{RMSE}_{\mathrm{joint}}
			&=
			\sqrt{
				\frac{
					\mathrm{RMSE}_{+}^{2}
					+
					\mathrm{RMSE}_{-}^{2}
				}{2}
			},
			\\
			\rho_{\mathrm{joint}}
			&=
			\frac{
				\rho_{+}
				+
				\rho_{-}
			}{2}.
		\end{split}
		\label{eq:joint_metrics}
	\end{equation}
	
	\begin{table}[!h]
		\caption{Evaluation results of the proposed model.}
		\label{tab:metrics}
		\centering
		\small
		\renewcommand{\arraystretch}{1.12}
		\setlength{\tabcolsep}{10pt}
		\begin{tabular}{p{0.58\columnwidth}c}
			\hline
			Metric & Result \\
			\hline
			Peak-time MAE & 0.36~ms \\
			Peak-amplitude MAPE & 4.38\% \\
			Joint-boundary RMSE & 0.33~kHz \\
			Joint-boundary correlation & 0.69 \\
			\hline
		\end{tabular}
	\end{table}
	
	As shown in Table~\ref{tab:metrics}, the small peak-level errors indicate that the model follows the timing and amplitudes of the main periodic peaks well. The boundary-level results further show that the model captures the main temporal variation of the measured Doppler extent, although some weak and irregular changes are not fully reproduced.
	
	\section{Conclusion}
	
	This paper presented a 15~GHz monostatic channel measurement and a compact measurement-based model for UAV micro-Doppler features. The measurements revealed recurring blade-induced Doppler peaks and weaker or occasionally absent negative-frequency responses. Based on these observations, a modified-sinusoidal model was developed, in which a peak-shape factor controls the temporal concentration of the periodic peaks, while direction-dependent scaling factors represent the unequal responses in the two Doppler directions. The model was evaluated at both the peak and boundary levels, achieving a peak-time MAE of 0.36~ms, a peak-amplitude MAPE of 4.38\%, a joint-boundary RMSE of 0.33~kHz, and a joint correlation coefficient of 0.69. These results indicate that the proposed model captures the main periodic and direction-dependent variations of the measured Doppler boundaries. Overall, the model provides a compact measurement-based description of UAV micro-Doppler features for low-altitude ISAC channels.
	
	\section*{Acknowledgment}
	
	This work was supported in part by Mobile Information Networks-National Science and Technology Major Project under Grant 2025ZD1302000.

\end{document}